\documentclass[
  aps,
  pra,
  reprint,
  superscriptaddress,
  nofootinbib,
  longbibliography
]{revtex4-2}

\usepackage[T1]{fontenc}
\usepackage[utf8]{inputenc}
\usepackage{lmodern}
\usepackage{amsmath,amssymb,mathtools}
\usepackage{bm}
\usepackage{physics}
\usepackage{graphicx}
\usepackage{booktabs}
\usepackage{dcolumn}
\usepackage[dvipsnames]{xcolor}
\usepackage{mathrsfs}
\usepackage[colorlinks=true,citecolor=blue,linkcolor=blue,urlcolor=blue]{hyperref}

\graphicspath{{figures/}}

\begin{document}

\title{Phase estimation and loss asymmetry in passive and active interferometry}

\author{Hasan Mermer}
\email{hmermer20@ku.edu.tr} 

\affiliation{Department of Physics, Koç University, 34450 Sarıyer, Istanbul, Türkiye}

\author{Özgür E. Müstecaplıoğlu}
\affiliation{Department of Physics, Koç University, 34450 Sarıyer, Istanbul, Türkiye}
\affiliation{TÜBİTAK Research Institute for Fundamental Sciences (TBAE), 41470 Gebze, Kocaeli, Türkiye}

\author{Matteo G. A. Paris}
\affiliation{Dipartimento di Fisica, Università  di Milano, 20133 Milano, Italy}

\date{\today}

\begin{abstract}
We analyze the role of asymmetric loss in interferometric phase detection, focusing on how the allocation of loss between the phase-encoding and reference arms affects the phase sensitivity at fixed energy. We first consider a passive scheme, where a coherent state is mixed with squeezed vacuum at a balanced beam splitter, and derive the phase quantum Fisher information (QFI) as an explicit function of the mean transmissivity and a normalized loss-asymmetry parameter. We show that, at fixed energy, the QFI is not symmetric with respect to the loss distribution: protecting the phase-encoding arm systematically enhances phase information, and this enhancement is monotonic in the asymmetry for any squeezing fraction. We also show that exploiting this asymmetry can yield a higher phase QFI than a symmetric reference even under greater mean loss, demonstrating that favorable loss allocation can outweigh increased overall loss. We then compare this passive scheme with an active interferometer employing a parametric amplifier as the mixing element. In contrast to the passive case, the active scheme displays a non-monotonic dependence on loss asymmetry, with local maxima emerging at moderate to large squeezing fractions. A direct ratio of the two QFIs reveals a crossover: the active scheme is advantageous when loss is biased toward the phase-encoding arm, whereas the passive scheme prevails when the phase arm is protected, with a slight passive advantage at symmetric loss. Our results show that loss asymmetry may represent a resource for phase estimation and provide quantitative criteria for choosing between passive and active mixing in the presence of losses.
\end{abstract}

\maketitle

\section{Introduction}
\label{sec:introduction}

Phase estimation is at the heart of quantum metrology~\cite{Giovannetti2004,Giovannetti2011,Demkowicz2015}, being crucial for applications ranging from gravitational-wave detection~\cite{LIGO2011} to biological sensing~\cite{Taylor2013} and magnetometry~\cite{Wasilewski2010}. In the ideal lossless setting, the precision achievable with a given probe is governed by the Quantum Cramér–Rao bound (QCRB), saturated by the symmetric logarithmic derivative (SLD) measurement, and the quantum Fisher information (QFI) provides the figure of merit for comparing probe states and measurement strategies \cite{BraunsteinCaves1994,Paris2009}. Gaussian states, i.e., those fully characterized by their displacement vector and covariance matrix, are particularly relevant in this context, as they are the natural states of linear optics and can be manipulated by symplectic transformations corresponding to beam splitters, phase shifts, squeezers, and parametric amplifiers \cite{Weedbrook2012,Adesso2014}. Precision bounds for Gaussian interferometry have been investigated for both passive and active configurations, including the optimization of input states under a mean-photon-number constraint~\cite{Sparaciari2015} and the influence of passive and active detection stages with nonunit detector efficiency~\cite{Sparaciari2016}.

Loss is the dominant obstacle to achieving quantum-enhanced sensitivity in realistic interferometers~\cite{Demkowicz2012,Kolodynski2013}. Its effect on phase estimation has been extensively studied for both passive and active configurations~\cite{Marino2012,Gao2016}, including the characterization of optimal probe states under loss~\cite{Demkowicz2009,Escher2011,Knysh2011,Dorner2009}. In a two-mode interferometer, however, loss is not characterized by a single number: the transmissivities of the phase-encoding and reference arms may differ, and the resulting asymmetry can affect the phase sensitivity in ways that the mean transmissivity alone does not capture. 

In this paper we address this question for two types of Gaussian interferometric schemes: a passive scheme mixing a coherent state with squeezed vacuum at a balanced beam splitter, and an active scheme mixing a coherent state with vacuum through a parametric amplifier. In both cases, the total mean photon number is fixed immediately before phase encoding.

\section{Gaussian Quantum States}

We consider $d$ bosonic modes described by annihilation operators
$\hat{a}_j$, $j=1,\ldots,d$, satisfying
$[\hat{a}_j,\hat{a}_k^\dagger]=\delta_{jk}\hat{I}$.
For each mode, we then define the quadrature operators
\begin{equation}
    \hat{q}_j=\frac{\hat{a}_j+\hat{a}_j^\dagger}{\sqrt{2}},
    \qquad
    \hat{p}_j=\frac{\hat{a}_j-\hat{a}_j^\dagger}{i\sqrt{2}},
\end{equation}
which obey the canonical commutation relations
$[\hat{q}_j,\hat{p}_k]=i\delta_{jk}\hat{I}$, with $\hbar=1$.
Collecting them into the vector
\begin{equation}
    \hat{\mathbf{R}}
    =(\hat{q}_1,\hat{p}_1,\ldots,\hat{q}_d,\hat{p}_d)^{\mathsf T},
\end{equation}
we associate each mode with a pair of coordinates in the
$2d$-dimensional optical phase space. The commutation relations
can then be written compactly as
\begin{equation}
    [\hat{R}_j,\hat{R}_k]
    =i\Omega_{jk}\hat{I},
    \qquad j,k=1,\ldots,2d,
\end{equation}
where
\begin{equation}
    \mathbf{\Omega}
    =\bigoplus_{j=1}^{d}\mathbf{\Omega}_1,
    \qquad
    \mathbf{\Omega}_1=
    \begin{pmatrix}
        0 & 1\\
        -1 & 0
    \end{pmatrix}
\end{equation}
is the matrix representing the canonical symplectic form.

A bosonic Gaussian state $\hat{\rho}_G$ is a quantum state
whose Wigner function is Gaussian in optical phase space.
It is fully characterized by its first moments and covariance
matrix~\cite{Olivares2012}. The first moments form the displacement vector,
\begin{equation}
    \mathbf{d}
    =\langle\hat{\mathbf{R}}\rangle
    =\operatorname{Tr}\!\left[\hat{\rho}_G\hat{\mathbf{R}}\right],
\end{equation}
while the covariance matrix describes the quadrature
fluctuations and their correlations~\cite{Simon1994}. Its entries are defined as
\begin{equation}
    V_{ij}
    =\left\langle
    \left\{\Delta\hat{R}_i,\Delta\hat{R}_j\right\}
    \right\rangle,
    \qquad
    \Delta\hat{R}_i=\hat{R}_i-d_i\hat{I},
\end{equation}
where $\{\hat{A},\hat{B}\}=\hat{A}\hat{B}+\hat{B}\hat{A}$
denotes the anticommutator.
These two quantities are enough to characterize a gaussian state. Here we made a convention choice and did not include a prefactor of $1/2$ in the definition of the Covariance Matrix, which results in $\mathbf{V}_{\text{vac}} = \mathbf{I}_{2d} $, the covariance matrix of the $d$-mode vacuum, where $\mathbf{I}_n$ is the $n \times n$ identity matrix.

A convenient way to evolve a system probed with a gaussian state is using the Heisenberg Picture, where the quadrature operators transform linearly under gaussian unitaries~\cite{Arvind1995}. More specifically, the evolution of the quadrature operators ($\hat{\mathbf{R}}$) under a gaussian unitary operator ($\hat{U}_G$) is represented by a symplectic transformation ($\mathbf{S}$) linearly in the optical phase space:
\begin{equation}
    \hat{\mathbf{R}}'= \hat{U}^{\dagger}_G\hat{\mathbf{R}}\hat{U}_G = \mathbf{S}\hat{\mathbf{R}},
\end{equation}
where $\mathbf{S}$ is a real $2d \times 2d$ matrix that preserves the symplectic form
\begin{equation}
    \mathbf{S}\mathbf{\Omega}\mathbf{S}^{\mathsf T} = \mathbf{\Omega}.
\end{equation}
Similarly, the displacement vector $\mathbf{d}$ and the covariance matrix $\mathbf{V}$ transform as follows:
\begin{equation}
    \mathbf{d}' = \mathbf{S}\mathbf{d}, \quad \mathbf{V}'= \mathbf{S}\mathbf{V}\mathbf{S}^{\mathsf T}.
\end{equation}
Since we only need $(\mathbf{d}, \mathbf{V})$ pair for a gaussian state, this gives a complete description of the evolution of the system~\cite{Weedbrook2012,Adesso2014}.

\section{Quantum parameter estimation}
In physics, there are some quantities that are not directly observable, either due to theoretical principles or experimental limitations. Those quantities can only be accessed via indirect means of measurement, usually done with measuring another observable, whose measured set of data encodes the information about the wanted quantity. This is the estimation problem, and the solution is finding an estimator function $\hat{\lambda}= \hat{\lambda}(x_1,x_2,...) $ that maps the set of measured data $\chi \subseteq \{ x_i\}_i$ (directly observable quantity) to the parameter space (quantity of interest, not directly observable). Classical estimation theory dictates a lower bound for the variance of any unbiased estimator, given by the Classical Cramér-Rao bound~\cite{Paris2009} 
\begin{equation}\label{eq:Cramer}
    V(\lambda) \geq \frac{1}{lF(\lambda)},
\end{equation}
where $l$ is the number of repeated independent measurements and $F(\lambda)$ is the Classical Fisher Information
\begin{equation}\label{eq:CFI}
    F(\lambda) = \int p(x|\lambda)\left [ \frac{\partial\ln p(x|\lambda)}{\partial \lambda} \right ]^2 dx
\end{equation}
where $p(x|\lambda)$ is defined as the conditional probability of outcome $\chi$ when the parameter is known to be $\lambda$. 
The highest sensitivity is achieved when the bound is saturated, where the estimator is called optimal.

Since the classical Fisher Information depends on the specific choice of the measurement $\chi$, one can ask the question 'What is the ultimate value of $F(\lambda)$ with respect to varied $\chi$?'. The question is answered with Quantum Estimation Theory: The parameter encoded quantum state $\rho_{\lambda}$ has the probability density function $p(x|\lambda)=\operatorname{Tr}[\Pi_x\rho_{\lambda}]$, which is dependent on a specific choice of measurement that are represented by Positive Operator Valued Measures (POVM), with which the Fisher information in \eqref{eq:CFI} is maximized to attain what is called the Quantum Fisher Information 
\begin{equation}
    \mathscr{H}(\lambda) = \operatorname{Tr}[\rho_\lambda L_{\lambda}^2]
\end{equation}
where $L_{\lambda}$ is the Symmetric Logarithmic Derivative (SLD) defined implicitly through the following equation:
\begin{equation}
    \frac{\{ L_{\lambda},\rho_{\lambda}\}}{2} = \frac{\partial\rho_{\lambda}}{\partial\lambda}.
\end{equation}
With QFI, the inequality \eqref{eq:Cramer} turns into Quantum Cramér-Rao bound~\cite{BraunsteinCaves1994,Paris2009}
\begin{equation}\label{eq:qcrb}
    V(\lambda) \geq \frac{1}{l\mathscr{H}(\lambda)}
\end{equation}
where we achieve ultimate sensitivity possible with saturating the bound. It turns out that the Classical Fisher Information is maximized (hence is equal to QFI) when the specific measurement (POVMs) is chosen to be the eigenprojectors of SLD. Notice that this doesn't tell anything about achieving the bound, but rather it is about deciding the optimal measurement strategy. The bound can be saturated with the right choice of a quantum estimator, which would be done using classical data processing upon measurement. For regular single-parameter models, asymptotic attainability can be established using adaptive measurements~\cite{BarndorffNielsenGill2000}.

There are different ways of calculating the QFI depending on the system and the state. Since we use covariance matrix and displacement vector for the description of the state, it is convenient to use a formula that uses them. For general single-mode Gaussian states, estimation bounds for parameters including phase and loss have been derived by Pinel et al.~\cite{Pinel2013}. Related moment-based formulations of the Gaussian QFI and SLD have been developed in Refs.~\cite{Monras2013,Jiang2014,GaoLee2014}. Multimode Gaussian QFIM expressions, SLDs, and conditions for saturability are discussed by \v{S}afr\'{a}nek~\cite{Safranek2019}. This formula is provided by Chang et al.~\cite{Chang2026} for multiparameter estimation, but we can modify it for single parameter to give the following:
\begin{equation}\label{eq:QFI-cov}
\begin{aligned}
\mathscr{H}(\lambda)
&= \frac{1}{2}\,\operatorname{vec}\!\left[\frac{\partial \mathbf{V}}{\partial \lambda}\right]^{\mathsf T}
\left(\mathbf{V} \otimes \mathbf{V} - \mathbf{\Omega} \otimes \mathbf{\Omega}\right)^{-1}
\operatorname{vec}\!\left[\frac{\partial \mathbf{V}}{\partial \lambda}\right] \\
&\quad + 2\left(\frac{\partial \mathbf{d}}{\partial \lambda}\right)^{\mathsf T}\mathbf{V}^{-1}
\left(\frac{\partial \mathbf{d}}{\partial \lambda}\right)
\end{aligned}
\end{equation}
where $\operatorname{vec}[\mathbf{A}]$ stands for the vectorization of the matrix $\mathbf{A}$.

\section{THE MODEL}
\label{sec:model}

We consider two Gaussian interferometric schemes that differ in their input states and mixing strategies, while sharing the same phase encoding and loss stages. This section introduces both configurations, the parametrization of asymmetric loss, and the common energy constraint. We first investigate the passive scheme in Sec.~\ref{sec:phase-results} including a detailed analysis of whether asymmetric loss allocation can compensate for increased mean loss. We then examine the active scheme and compare the two configurations under the same energy and loss conditions in Sec~\ref{sec:scheme-comparison}.

\subsection{Probe States and Interferometric Evolution}
\label{subsec:ProbeState}

\begin{figure}[!t]
    \centering
    \includegraphics[width=\columnwidth]{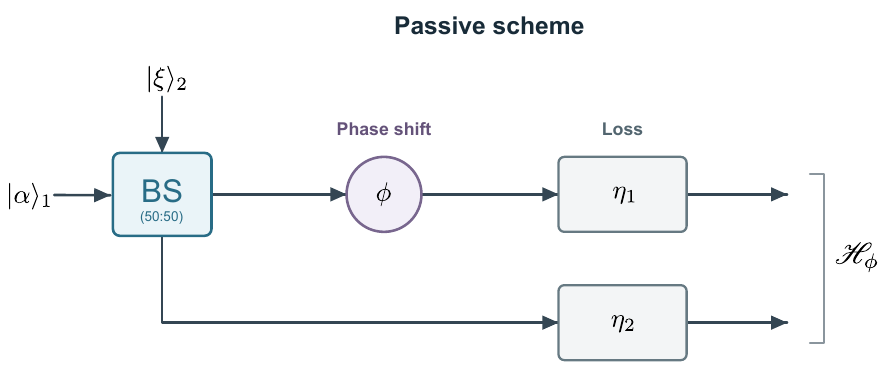}

    \medskip

    \includegraphics[width=\columnwidth]{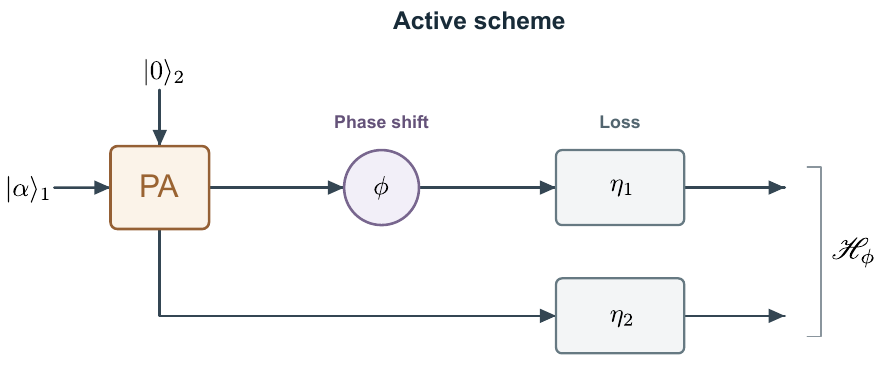}
    \caption{Interferometric models: passive (top) and active (bottom).}
    \label{fig:interferometers}
\end{figure}

Both configurations involve two bosonic modes, with the phase encoded in the first mode. The distinction between single-arm phase estimation and phase-difference estimation without an external phase reference is important when interpreting QFI bounds~\cite{Jarzyna2012}. In the passive scheme, a coherent state with amplitude $\alpha = \beta + i\gamma$ is combined with a squeezed vacuum state with squeezing parameter $\xi = se^{i\delta}$~\cite{Caves1981,PezzeSmerzi2008}. The probe state is
\begin{equation}\label{eq:probe1}
    |\psi\rangle_P = |\alpha \rangle\otimes|\xi\rangle,
\end{equation}
where $\beta$, $\gamma$, $s$, $\delta$ $\in \mathbb{R}$ and $i$ is the imaginary unit. We first send this probe through a balanced Beam Splitter whose symplectic matrix has the form
\begin{equation}\label{bs:matrix}
    \mathbf{S}_{BS} = \frac{1}{\sqrt{2}}\begin{pmatrix}
        \mathbf{I}_2 & \mathbf{I}_2 \\
        -\mathbf{I}_2 & \mathbf{I}_2
    \end{pmatrix}.
\end{equation}
In the active scheme, the probe consists of a coherent state in the first mode and a vacuum state in the second,
\begin{equation}\label{eq:probe2}
    |\psi \rangle_A  = |\alpha\rangle \otimes |0\rangle.
\end{equation}
The two modes are mixed by a parametric amplifier~\cite{Yurke1986,Plick2010}, described by the symplectic matrix
\begin{equation}\label{eq:PA}
    \mathbf{S}_{\text{PA}} = \begin{pmatrix}
        \cosh{r}\mathbf{I}_2 & \sinh{r}\mathbf{Z} \\
        \sinh{r} \mathbf{Z} & \cosh{r} \mathbf{I}_2
    \end{pmatrix}, \quad \mathbf{Z}= \begin{pmatrix}
        1 & 0 \\
        0 & -1 
    \end{pmatrix},
\end{equation}
Here, $r$ is the active mixing parameter. Parametric-amplifier-based interferometers have also been realized experimentally~\cite{Jing2011,Hudelist2014}. Unlike the beam splitter, the parametric amplifier does not conserve the total mean photon number. The two schemes therefore differ in how squeezing is established: The passive scheme supplies the squeezing through input, whereas the active scheme generates the squeezing during the mixing. Following the mixing, input states of both schemes are encoded with the phase $\phi$ in the first mode, whose transformation is described by
\begin{equation}
    \mathbf{S}_{\phi} = \begin{pmatrix}
        \mathbf{R}(\phi) & \mathbf{0} \\
        \mathbf{0} & \mathbf{I}_2
    \end{pmatrix}, \quad \quad \mathbf{R}(\phi) = \begin{pmatrix}
        \cos{\phi} & \sin{\phi} \\
        -\sin{\phi} & \cos{\phi}
    \end{pmatrix}.
\end{equation}
If ($\mathbf{V}_{\psi_i}$, $\mathbf{d}_{\psi_i}$) is the covariance matrix and the displacement vector pair of the probe state for the scheme $i \in \{P, A\}$, we can describe the action of the two operations (mixing and phase encoding) using the symplectic evolution as
\begin{equation}
    \mathbf{V}_i'= \mathbf{S}_\phi\left ( \mathbf{S}_{i} \mathbf{V}_{\psi_i} \mathbf{S}_{i}^{\mathsf T}\right ) \mathbf{S}_\phi^{\mathsf T}, \qquad \mathbf{d}_i'= \mathbf{S}_\phi \mathbf{S}_{i}\mathbf{d}_{\psi_i},
\end{equation}
where ($\mathbf{V}_i'$, $\mathbf{d}_i'$) is the evolved covariance matrix and displacement vector pair, and we implicitly defined $\mathbf{S}_{P} := \mathbf{S}_{BS}$ and $\mathbf{S}_{A} := \mathbf{S}_{PA}$.
Finally, for each scheme, both modes are sent to an independent loss channel modeled by coupling the mode to an environmental vacuum mode through a fictitious Beam Splitter, whose transmissivity is $\eta_j \in [0,1]$, $j\in \{ 1,2\}$ for the two modes~\cite{Weedbrook2012}. The environment is then traced out and we end up with a non-unitary, non-symplectic gaussian transformation that describes the loss-channel evolution in the optical phase space, whose matrix transformation is given by the following~\cite{Caruso2008}:
\begin{equation}\label{finalV-d}
    \mathbf{V}^f_i = \mathbf{L}^\dagger \mathbf{V}_i'\mathbf{L} + \left (  \mathbf{I}_4 - \mathbf{L}\mathbf{L}^\dagger \right ), \quad \mathbf{d}^f_i = \mathbf{L}\mathbf{d}_i',
\end{equation}
where $\mathbf{L}
=
\sqrt{\eta_1}\,\mathbf{I}_2
\oplus
\sqrt{\eta_2}\,\mathbf{I}_2$.
The passive and active configurations are illustrated in Fig.~\ref{fig:interferometers}.

\subsection{The Loss}
\label{sec:asymmetry}

In both configurations, loss - or attenuation in general - is characterized by the two transmissivities
\begin{equation}
    \eta_1, \eta_2 \in [0,1],
\end{equation}
where $\eta_1$ belongs to the phase-encoding arm, the first mode, and $\eta_2$ belongs to the reference arm, the second mode. For each mode, $\eta_j=0$ represents complete loss, whereas $\eta_j=1$ represents perfect transmission. For the phase sensitivity, although the overall level of loss is important, it is not enough to unlock the full potential of loss optimization. We also need to consider the allocation between the arms to search for a better sensitivity. Two interferometers, that have the same total average transmission while having a different distribution of the losses in the arms, may have different phase sensitivities if the two modes of the probe is correlated. We therefore treat the total and allocated loss as separate variables throughout the analysis.

We do the separation by introducing the mean transmissivity 
\begin{equation}
    \Bar{\eta} =\frac{\eta_1 + \eta_2}{2},
\end{equation}
where $1-\Bar{\eta}$ represents the mean loss of the two modes. For a fixed value of $\Bar{\eta}$, the remaining degree of freedom belongs to the difference of the transmissivities. Before it is introduced, we want to make sure that the variables of interest fit in a range of numbers that would be easy to read intuitively. We therefore define 
\begin{equation}
    m = \min(\Bar{\eta}, 1-\Bar{\eta}),
\end{equation}
and write 
\begin{equation}
    \begin{aligned}
        \eta_1 = \Bar{\eta} + \tau m, \\
    \eta_2 = \Bar{\eta} - \tau m,
    \end{aligned}
\end{equation}
where \textit{the asymmetry parameter} $\tau$, which measures the difference in transmissivities and their allocations to the modes, is in the range $\tau\in[-1,+1]$ for every $\Bar{\eta} \in (0,1)$, with normalization set by $m$. At $\bar{\eta}=0$ or $1$, $m=0$ and both arm transmissivities are fixed, so the normalized asymmetry is not defined. More specifically, $\tau=0$ means symmetric transmissivity 
\begin{equation}
    \tau=0 \iff \eta_1 = \eta_2 = \Bar{\eta},
\end{equation}
whereas positive $\tau$ results in high transmissive and low loss phase-encoding (the first mode) arm 
\begin{equation}
    \tau > 0 \iff \eta_1 > \eta_2.
\end{equation}
Conversely, $\tau<0$ favors the reference arm (the second mode) in terms of transmissivity. 
This parametrization is used throughout the analysis of both schemes. Varying $\tau$ at fixed $\bar{\eta}$ isolates the effect of allocation, while varying both allows us to examine the competition between redistribution and increased mean loss.

\subsection{Fixed Energy Condition}
\label{subsec:energy}

The precision in phase estimation is generally improved as the probe energy is increased \cite{LangCaves2013,Monras2006}. Consequently, optimizing the probe without imposing any energy constraint would result in a trivial and unrealistic enhancement of the precision. To distinguish the improvements arising from the physical structure of the probe from its allocated energy resource, we performed the analysis at a fixed energy.
For both schemes, as a type of energy resource, we will consider the total mean photon number. The energy will be fixed right after the mixing and just before the phase encoding. The total mean photon number at this stage is given by
\begin{equation}\label{eq:MeanN}
    N := \left \langle \sum_{k=1}^{2}\hat{a}_k^\dagger \hat{a}_k \right \rangle = \frac{1}{4} \operatorname{Tr}[\mathbf{V}_{\text{mix}}]+ \frac{1}{2}|\mathbf{d}_{\text{mix}}|^2-1,
\end{equation}
where ($\mathbf{V}_{\text{mix}}, \mathbf{d}_{\text{mix}}$) is the Covariance Matrix and displacement vector pair after the mixing (we dropped the indices that indicate the scheme type since both go through the same procedure).

We evaluate the energy after the mixing state because this is the part that actually enters the phase encoding, before which all resource allocations should be specified. In particular, passive mixing may redistribute the energy while preserving the total photon number, whereas active mixing might generate additional photons.
Fixing the resource during the probe preparation would therefore fail, in general, to include all the photons carrying information about the unknown phase in the resource budget. Fixing $N$ immediately before phase encoding therefore provides a common resource constraint for both configurations.

Accordingly, all calculations and plots displayed below are carried out within families of probes with constant $N$. This constraint ensures that all the enhancements in the sensitivity comes from the state structure, the allocation of the energy between the modes, or the loss configuration, rather than an increase in energy in the total energy incident on the sensing region.

\section{Phase Information and Loss allocation}
\label{sec:phase-results}

We first investigate the passive configuration defined in Sec.~\ref{subsec:ProbeState}. We examine its phase QFI and normalized sensitivity bound under loss allocation at fixed mean transmissivity. We then extend the analysis to configurations with greater mean loss, asking whether a favorable allocation can nevertheless outperform a symmetric reference.

\subsection{Phase QFI and Sensitivity Bounds vs Loss}

\begin{figure*}[t]
  \centering
  \includegraphics[width=\linewidth]{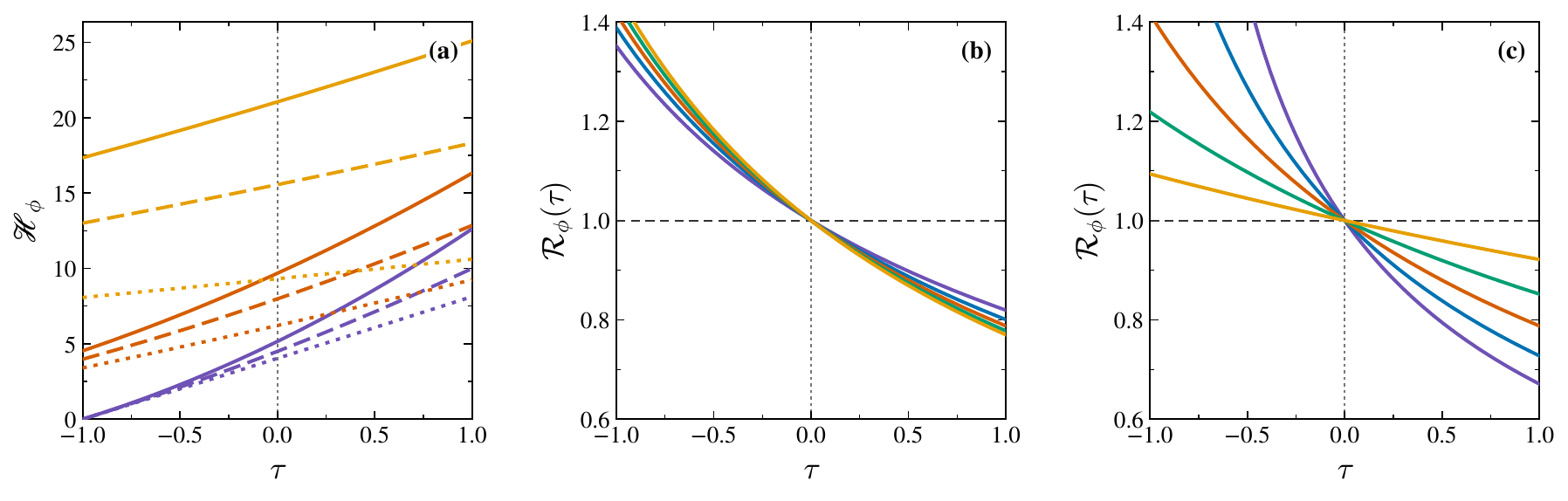}
  \caption{\textbf{Passive interferometer: phase QFI and normalized phase-sensitivity bounds versus relative loss asymmetry.}
The total mean photon number and coherent-state angle are fixed at $N=4$ and $\omega=\pi/4$. 
(a) Phase quantum Fisher information $\mathscr{H}_{\phi}$ for $\bar{\eta}=0.5,\,0.7,\,0.9$, shown in purple, orange, and gold, respectively. The dotted, dashed, and solid curves correspond to squeezing fractions $\mu=0.1,\,0.5,\,0.9$, respectively.
(b) Normalized phase-sensitivity bound at fixed $\bar{\eta}=0.7$ for $\mu=0.1,\,0.3,\,0.5,\,0.7,\,0.9$, shown in purple, blue, orange, green, and gold, respectively.
(c) The same normalized bound at fixed $\mu=0.5$ for $\bar{\eta}=0.5,\,0.6,\,0.7,\,0.8,\,0.9$, following the same color sequence.}
\label{fig:passive_qfi_bounds_tau}
  \label{fig:hphi_loss_asymmetry}
\end{figure*}

We begin by evaluating the phase Quantum Fisher Information, $\mathscr{H}_\phi$, for the passive scheme. The final covariance matrix and displacement vector, ($\mathbf{V}^f$, $\mathbf{d}^f$), are obtained by applying the mixing, phase encoding, and loss transformations described in Sec.~\ref{subsec:ProbeState}. Their explicit forms are given in Appendix~\ref{appendix:A}.  Substituting these quantities into Eq~\eqref{eq:QFI-cov} yields the phase QFI. Writing the coherent amplitude as $\alpha = \beta + i \gamma$ and the squeezing parameter as $\xi =se^{i\delta}$, we choose $\delta = 0$ to fix the squeezing orientation and obtain 
\begin{equation}
\begin{aligned}
\mathscr{H}_{\phi}
={}&
\frac{
2\beta^{2}\eta_{1}
\left(\eta_{2}e^{2s}+2-\eta_{2}\right)
}{
(\eta_{1}+\eta_{2})e^{2s}
+2-\eta_{1}-\eta_{2}
}
\\[1.5mm]
&+
\frac{
2\gamma^{2}\eta_{1}
\left[(2-\eta_{2})e^{2s}+\eta_{2}\right]
}{
(2-\eta_{1}-\eta_{2})e^{2s}
+\eta_{1}+\eta_{2}
}
\\[1.5mm]
&+
\frac{2\eta_{1}\sinh^{2}s}{\eta_{1}+\eta_{2}}
\frac{1}{
2+(\eta_{1}+\eta_{2})
(2-\eta_{1}-\eta_{2})\sinh^{2}s
}
\\[-0.5mm]
&\quad\times
\Bigl[
2(\eta_{1}+\eta_{2})^{2}\cosh^{2}s
\\[-0.5mm]
&\qquad
-\eta_{2}(\eta_{1}+\eta_{2})^{2}\sinh^{2}s
+2\eta_{2}(1-\eta_{1}-\eta_{2})
\Bigr].
\end{aligned}
\label{eq:CohSqzVacBS_phase_QFI}
\end{equation} 
Now we need to incorporate the fixed energy condition through a change of variables and write the phase information in terms of $N$. Using \eqref{eq:MeanN}, the total mean photon number for passive configuration is
\begin{equation}\label{energy:1}
    N = |\alpha|^2 + \sinh^2{s},
\end{equation}
through which we define 'the squeezing fraction' 
\begin{equation}
    \mu := \frac{\sinh^2{s}}{N}, \quad 1-\mu = \frac{|\alpha|^2}{N},
\end{equation}
which is the amount of the total energy resource that is allocated to the squeezed mode, where the remaining is the coherence fraction. We also define 'the coherence angle' $\omega$ as the angular alignment of the coherence amplitude to its real and imaginary components $\beta,\gamma$: 
\begin{equation}
    \beta = |\alpha| \cos{\omega}, \quad \gamma = |\alpha| \sin{\omega}. 
\end{equation}
Thus, we have the transformations
\begin{equation}
    \begin{aligned}
        s = \sinh^{-1}&{(\sqrt{\mu N})},  \quad  \beta = \sqrt{N(1-\mu)} \cos{\omega}, \\ & \gamma=\sqrt{N(1-\mu)} \sin{\omega}.
    \end{aligned}
\end{equation}
Now, using these new variables and the asymmetry parameter $\tau$ introduced in Sec.~\ref{sec:asymmetry}, we can rewrite $\mathscr{H}_\phi$ as follows:
\begin{equation}
\begin{aligned}
\mathscr{H}_{\phi}
={}&
\frac{
(\bar{\eta}+\tau\,m)N(1-\mu)\cos^{2}\omega
}{
\bar{\eta}\Sigma_\mu+1-\bar{\eta}
}
\\[-0.5mm]
&\quad\times
\Bigl[
2+(\bar{\eta}-\tau\,m)(\Sigma_\mu-1)
\Bigr]
\\[1mm]
&+
\frac{
(\bar{\eta}+\tau\,m)N(1-\mu)\sin^{2}\omega
}{
(1-\bar{\eta})\Sigma_\mu+\bar{\eta}
}
\\[-0.5mm]
&\quad\times
\Bigl[
2\Sigma_\mu
-(\bar{\eta}-\tau\,m)(\Sigma_\mu-1)
\Bigr]
\\[1mm]
&+
\frac{
(\bar{\eta}+\tau\,m)\mu N
}{
\bar{\eta}
\left[
1+2\bar{\eta}(1-\bar{\eta})\mu N
\right]
}
\\[-0.5mm]
&\quad\times
\Bigl[
4\bar{\eta}^{2}(1+\mu N)
-2(\bar{\eta}-\tau\,m)\bar{\eta}^{2}\mu N
\\[-0.5mm]
&\hspace{35mm}
+(\bar{\eta}-\tau\,m)(1-2\bar{\eta})
\Bigr].
\end{aligned}
\label{eq:phase_QFI_fixed_energy}
\end{equation}
where $\Sigma_\mu
=
1+2\mu N+2\sqrt{\mu N(1+\mu N)}$.

From~\eqref{eq:phase_QFI_fixed_energy}, it can be immediately seen that the phase information not only depends on the total transmissivity, but also individual transmissivities independently. That is, two interferometers with the same total transmissivity can have different phase information with different loss allocations. Figure~\ref{fig:hphi_loss_asymmetry}(a) illustrates this dependence at fixed total mean photon number $N=4$ and coherent angle $\omega = \pi/4$. Colors distinguish the mean transmissivities $\bar{\eta} = 0.5, \, 0.7, \, 0.9$, while dotted, dashed, and solid lines correspond to squeezing fractions $\mu= 0.1,\,0.5, \, 0.9$, respectively. For every parameter combination shown, the phase QFI $\mathscr{H}_\phi$ increases monotonically with $\tau$. This behavior is not a direct consequence of reducing the overall loss, since $\bar{\eta}$ remains fixed along each curve. Instead, increasing $\tau$ simultaneously increases $\eta_1$ and decreases $\eta_2$: The phase-encoding arm becomes less lossy, but the reference arm becomes more lossy. Although the phase is encoded only in the first mode, the reference mode is correlated with it after mixing and contributes to the information accessible through joint measurements. The monotonic behavior in Fig.~\ref{fig:hphi_loss_asymmetry}(a) establishes that, for the passive configuration, the benefit of preserving the phase-encoding mode outweighs the penalty of degrading the reference mode throughout the redistribution interval $\tau \in[0,1]$.  

The dependence on $\bar{\eta}$ also reflects the physical range of transmissivities available during redistribution. Since $m = \min(\bar{\eta}, 1-\bar{\eta})$, sweeping $\tau$ from $-1$ to $1$ varies the phase-arm transmissivity $\eta_1$ over $[0,1]$ for $\bar{\eta}=0.5$, $[0.4,1]$ for $\bar{\eta}=0.7$, and $[0.8,1]$ for $\bar{\eta}=0.9$. Thus, equal changes in the normalized asymmetry do not correspond to equal changes in the individual transmissivities across the three families. In particular, at $\bar{\eta} = 0.5$ and $\tau=-1$, the phase arm is completely lost and the phase QFI vanishes. For the higher mean transmissivities, the phase arm retains nonzero transmission even at the most unfavorable allocation, $\tau =-1$. Comparisons between the slopes of the different families should therefore account for this normalization.

Within each mean-transmissivity family, the larger squeezing fractions yield higher phase QFI. Since $N$ is fixed, increasing $\mu$ reallocates energy from the coherent mode to squeezed vacuum input; it does not increase the total sensing resource. This change in probe composition therefore indicates an advantage for the parameters considered. Nevertheless, all three squeezing fractions display the same preference for positive asymmetry. For the configurations shown, the largest QFI is attained at the positive asymmetry boundary, $\tau \to 1$. Whether this preference persists when the probe and mixing operations are changed is examined in Sec.~\ref{sec:scheme-comparison}

The implications for phase sensitivity can be expressed using the quantum Cramér-Rao bound, Eq.~\eqref{eq:qcrb}. For single parameter estimation, the QFI is locally attainable by an optimal measurement, and the corresponding variance bound can be approached asymptotically under suitable regularity conditions~\cite{Paris2009,BarndorffNielsenGill2000}. We define the per-copy phase-sensitivity bound as
\begin{equation}
    \delta\phi (\tau) := \frac{1}{\sqrt{\mathscr{H}_\phi(\tau)}}.
\end{equation}
To isolate and see the effect of the redistribution of the loss between the arms, we normalize $\delta\phi$ with respect to its value at the symmetric configuration, for $\tau=0$:
\begin{equation}\label{eq:sensitivity_ratio}
    \mathcal{R}_\phi(\tau) := \frac{\delta\phi(\tau)}{\delta\phi(0)} = \sqrt{\frac{\mathscr{H}_\phi(0)}{\mathscr{H}_\phi(\tau)}}.
\end{equation}
By construction, $\mathcal{R}_\phi(0)=1$ and a value of $\mathcal{R}_\phi(\tau) < 1$ indicates that the chosen asymmetric allocation has a lower phase-sensitivity bound with respect to symmetric loss, whereas $\mathcal{R}_\phi(\tau)>1$ indicates a higher bound. Figure \ref{fig:hphi_loss_asymmetry}(b) shows this ratio at fixed $\bar{\eta} = 0.7$ for $\mu=0.1, \, 0.3, \, 0.5, \, 0.7, \, 0.9$. For all squeezing fractions shown, the normalized bound decreases with $\tau$, corresponding to the increase in QFI observed in panel (a). Larger squeezing fractions produce a greater improvement for $\tau \geq 0$, but also a greater penalty for $\tau \leq 0$. Thus, increasing the squeezing fraction makes the sensitivity more responsive to how loss is allocated in the arms. 
Figure~\ref{fig:hphi_loss_asymmetry}(c) instead fixes $\mu =0.5$ and varies the mean transmissivity over $\bar{\eta} = 0.5, \, 0.6, \, 0.7, \, 0.8, \, 0.9$. The relative effect of redistribution is stronger for the lower mean transmissivities shown, while the curves remain closer to unity at higher transmission. Although all curves meet at $\tau =0$, their absolute sensitivity bounds are generally different. The normalization highlights how strongly each configuration benefits from, or is penalized by, asymmetric loss. Together, panels (b) and (c) quantify the relative sensitivity advantage of protecting the phase arm for the passive configurations considered.

\subsection{Exploiting asymmetry}

\begin{figure*}[tbp]
  \centering
  \includegraphics[width=\textwidth]{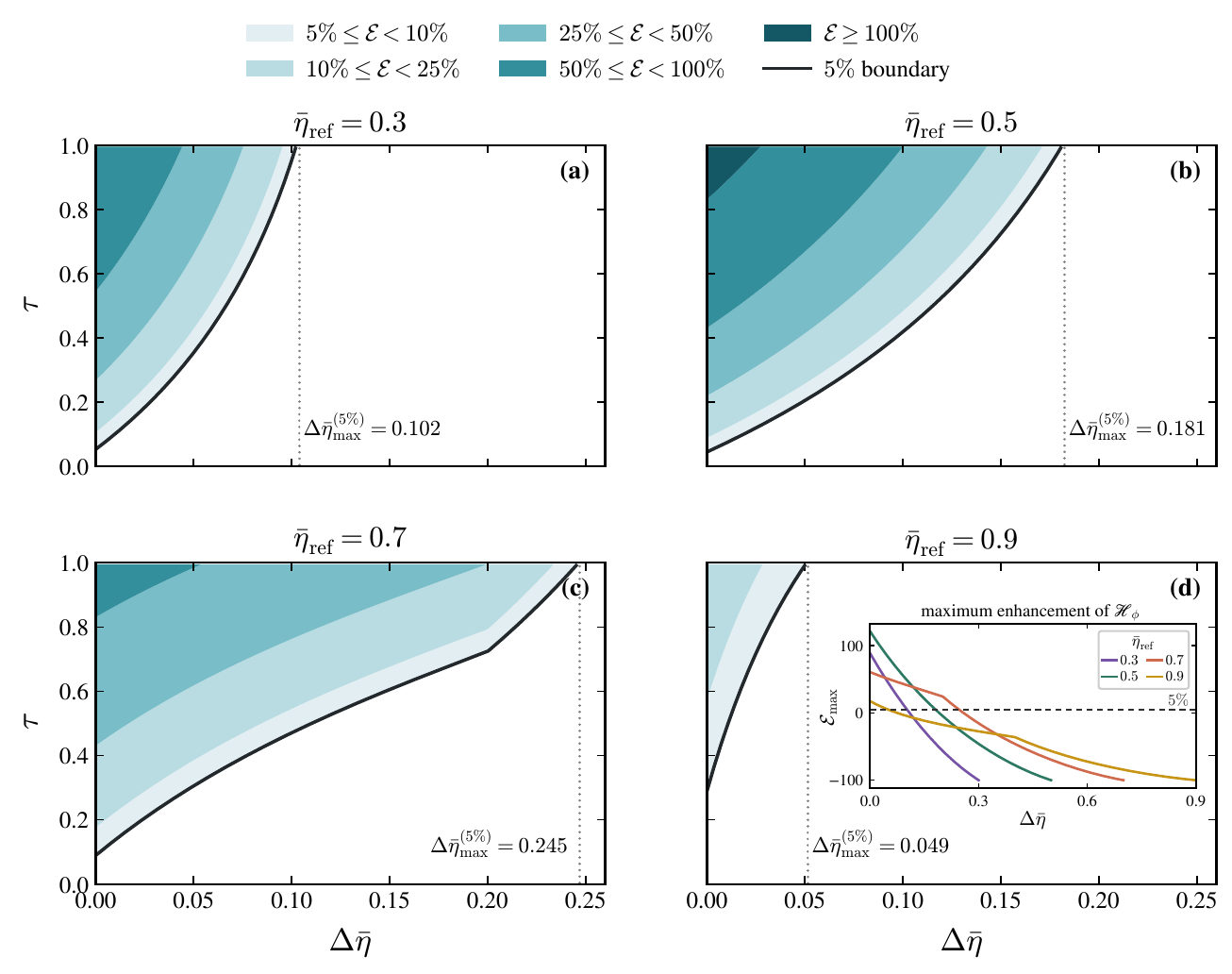}
  \caption{\textbf{Phase-QFI enhancement of the passive interferometer under increased mean loss.} The total mean photon number, squeezing fraction, and coherent-state angle are fixed at $N=4$, $\mu=0.5$, and $\omega=\pi/4$, respectively. Each panel compares a candidate configuration $(\bar{\eta}_{\mathrm{cand}},\tau)$ with a symmetric reference configuration $(\bar{\eta}_{\mathrm{ref}},0)$, subject to $\bar{\eta}_{\mathrm{cand}}<\bar{\eta}_{\mathrm{ref}}$. Only regions satisfying $\mathcal{E}\geq5\%$ are displayed. The solid black curve denotes the $\mathcal{E}=5\%$ threshold.
The vertical dotted lines mark the largest additional mean loss for which an enhancement of at least $5\%$ remains possible: $\Delta\bar{\eta}_{\max}^{(5\%)}=0.102$, $0.181$, $0.245$, and $0.049$ in panels (a)--(d), respectively.
The inset in panel (d) shows the maximum enhancement attainable at each $\Delta\bar{\eta}$ for all four reference transmissivities; its horizontal dashed line marks the $5\%$ threshold.}
  \label{fig:passive_artificial_enhancement}
\end{figure*}

For the passive scheme, the preceding analysis showed that for fixed probe parameters and a fixed relative loss allocation, reducing the mean transmissivity -and therefore increasing the mean loss- generally decreases the phase information. It also revealed that, at fixed mean transmissivity, the phase information can be increased by redistributing the available transmissivity to the phase-encoding arm. This motivates the following question: Can a sufficiently asymmetric loss allocation compensate for an increase in the mean loss? In other words, can a more lossy but suitably asymmetric interferometer contain more phase information than a less lossy symmetric one? 

To answer this question, we set different symmetric reference configurations, each of which is characterized by their mean transmissivity $\bar{\eta}_{\text{ref}}$ and symmetric loss $\tau = 0$, such that
\begin{equation}
    \eta_{\text{1,ref}} = \eta_{\text{2,ref}} = \bar{\eta}_{\text{ref}} .
\end{equation}
We then look for candidate configurations which have lower mean transmissivity, $\bar{\eta}_\text{cand} < \bar{\eta}_\text{ref}$, and an asymmetric loss allocation, with a larger phase information. The reference and candidate configurations have the same total mean photon number, squeezing fraction, and coherent state angle. Consequently, the analysis changes only the loss channel and its allocation between the two arms. We now define the additional mean loss of the candidate as
\begin{equation}
    \Delta\bar{\eta}
    =
    \bar{\eta}_{\mathrm{ref}}
    -
    \bar{\eta}_{\mathrm{cand}}
    >0.
    \label{eq:additional_mean_loss}
\end{equation}
Since the mean loss is $1-\bar{\eta}$, a positive $\Delta\bar{\eta}$ means that the candidate configuration is, on average, more lossy than the reference. 
We also define the relative phase-QFI enhancement given by the following: 
\begin{equation}
    \mathcal{E}
    =
    100
    \left[
    \frac{
    \mathscr{H}_{\phi}
    (\bar{\eta}_{\mathrm{cand}},\tau)
    }{
    \mathscr{H}_{\phi}
    (\bar{\eta}_{\mathrm{ref}},0)
    }
    -1
    \right]\%,
    \label{eq:artificial_qfi_enhancement}
\end{equation}
where $\mathcal{E} >  0$ indicates that the candidate asymmetric configuration contains more information than the symmetric reference configuration. 

Figure~\ref{fig:passive_artificial_enhancement} shows the resulting advantageous regions for the passive interferometer at fixed $N=4$, $\mu=0.5$ and $\omega=\pi/4$. The four panels correspond to $\bar{\eta}_\text{ref} = 0.3, 0.5, 0.7$ and $0.9$, respectively. The horizontal axis labels the additional mean loss $\Delta\bar{\eta}$, while the vertical axis labels the relative loss asymmetry $\tau$. The blue colored regions contain candidate configurations satisfying $\mathcal{E} \geq 5\%$, with darker colors representing stronger enhancements. For every reference configuration chosen, the advantageous regimes only occur for positive $\tau$, which shows that the additional mean loss can be compensated only when the remaining transmissivity is sufficiently concentrated in the phase-encoding arm. Moreover, the minimum asymmetry required for enhancement generally increases with $\Delta\bar{\eta}$; as the candidate becomes more lossy on average, stronger protection of the phase arm is needed. The vertical dotted lines indicate the largest additional mean loss for which an enhancement of at least $5\%$ can still be achieved. For each fixed reference transmissivity $\bar{\eta}_{\mathrm{ref}}$,
this limiting value is defined by
\begin{equation}
\Delta\bar{\eta}_{\max}^{(5\%)}
=
\max
\left\{
\Delta\bar{\eta}
\;\middle|\;
\exists\,\tau\in[0,1]
\text{ such that }
\mathcal{E}\geq 5\%
\right\}.
\label{eq:max_additional_mean_loss}
\end{equation}
The obtained values are displayed on figure~\ref{fig:passive_artificial_enhancement}, which are $\Delta\bar{\eta}^{(5\%)}_{\text{max}}\approx 0.102$, $0.181$, $0.245$, $0.049$ for each $\bar{\eta}_\text{ref}$ respectively, with the largest occurring at $\bar{\eta}_{\text{ref}} = 0.7$. The compensation capacity ($\Delta\bar{\eta}^{(5\%)}_\text{max}$) starts monotonic across the first three sampled $\bar{\eta}_\text{ref}$  values, but then sharply decreases for $\bar{\eta}_\text{ref} = 0.9$. This behavior reflects the competition between the transmissivity available to the candidate and the phase information of the symmetric reference. For lower reference transmissivities, increasing $\bar{\eta}_\text{ref}$ allows the candidate to retain a more transmissive phase arm, while still benefiting substantially from an asymmetric allocation. Across the first three references, this benefit permits progressively larger increases in mean loss to be compensated. However, as $\bar{\eta}_\text{ref}$ approaches unity, the symmetric reference itself becomes too informative, whereas candidate's phase-arm transmissivity remains bounded $\eta_\text{1,cand} \leq 1$. The diminishing scope for protecting the phase-encoding arm eventually limits redistribution advantage, accounting for the substantially smaller $\Delta\bar{\eta}^{(5\%)}_\text{max}$ value for $\bar{\eta}_\text{ref} = 0.9$. 
The inset in panel (d) provides a complementary summary. For each reference transmissivity, it shows the maximum enhancement obtainable by optimizing over $\tau$:
\begin{equation}
    \mathcal{E}_{\max}
    =
    \max_{0\leq\tau\leq1}
    \mathcal{E}
    \left(
    \Delta\bar{\eta},
    \tau;
    \bar{\eta}_{\mathrm{ref}}
    \right).
    \label{eq:maximum_artificial_enhancement}
\end{equation}
Thus, each point in the inset represents the strongest phase-QFI enhancement available at the corresponding additional mean loss. At $\Delta\bar{\eta} =0$, the candidate and reference have the same mean transmissivity, and $\mathcal{E}_\text{max}$ measures the maximum gain produced solely by redistributing the loss between the two arms. For $\Delta\bar{\eta} > 0 $, the inset shows how much of this redistribution advantage survives when the candidate is additionally made more lossy. The horizontal dashed line in the inset marks $\mathcal{E}_{\text{max}} = 5\%$. When a curve lies below the dashed line, no physically allowed value of $\tau$ can produce the required $5\%$ enhancement. If $\mathcal{E}_\text{max}$ becomes negative, even the optimal loss allocation ($\tau$ for which $\mathcal{E}$ is maximized) cannot recover the phase information of the symmetric reference.

\section{comparison with Active Mixing}
\label{sec:scheme-comparison}

\subsection{Active Interferometry}
\label{subsec:ActvIntrf}

\begin{figure*}[t]
  \centering
  \includegraphics[width=\linewidth]{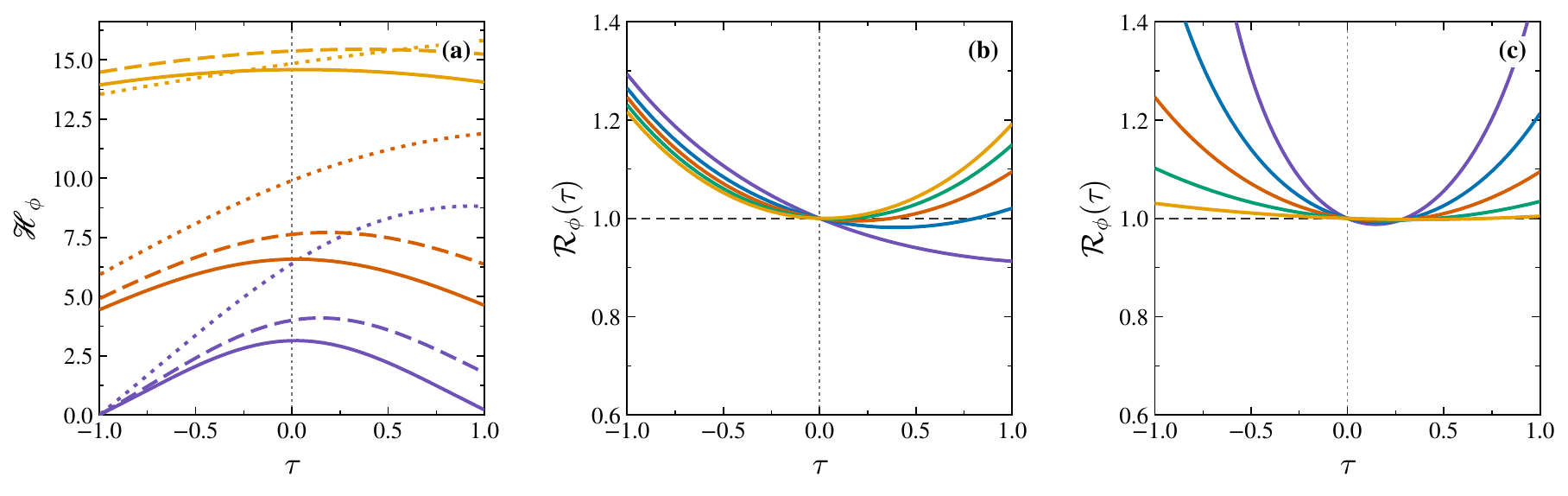}
  \caption{\textbf{Active interferometer: phase QFI and normalized phase-sensitivity bounds versus relative loss asymmetry.}
The total mean photon number is fixed after the active mixing operation at $N=4$, while the coherent-state angle is fixed at $\omega=\pi/4$. (a) Active-scheme phase quantum Fisher information $\mathscr{H}_{\phi}$ for $\bar{\eta}=0.5,\,0.7,\,0.9$, shown in purple, orange, and gold, respectively. The dotted, dashed, and solid curves correspond to squeezing fractions $\mu=0.1,\,0.5,\,0.9$, respectively.
(b) Normalized phase-sensitivity bound at fixed $\bar{\eta}=0.7$ for $\mu=0.1,\,0.3,\,0.5,\,0.7,\,0.9$, shown in purple, blue, orange, green, and gold, respectively.
(c) The same normalized bound at fixed $\mu=0.5$ for $\bar{\eta}=0.5,\,0.6,\,0.7,\,0.8,\,0.9$, following the same color sequence.}
\label{fig:active_qfi_bounds_tau}
  \label{fig:active_hphi_loss_asymmetry}
\end{figure*}

We now turn to the active configuration defined in Sec~\ref{subsec:ProbeState}. Using the same loss parametrization and fixed-energy condition, we examine how its phase sensitivity responds to loss allocation and compare it with the passive scheme. Optimal readout strategies for bright- and vacuum-seeded active interferometers have been analyzed in Ref.~\cite{Anderson2017}. Applying Eq.~\eqref{eq:QFI-cov} to the active output state gives

\begin{equation}
\begin{aligned}
    \mathscr{H}_{\phi}
=
4\eta_{1}\cosh^{2}r
&\Bigg[
\frac{
    |\alpha|^2\left(1+2\eta_{2}\sinh^{2}r\right)
}{
    1+
    2\left(
        \eta_{1}+\eta_{2}-2\eta_{1}\eta_{2}
    \right)\sinh^{2}r
}\\
&+
\frac{
    \eta_{2}\sinh^{2}r
}{
    1+
    \left(
        \eta_{1}+\eta_{2}-2\eta_{1}\eta_{2}
    \right)\sinh^{2}r
}
\Bigg].
\end{aligned}
\end{equation}
To use the energy variables as in ~\ref{subsec:energy}, just after the active mixing, we calculate the total mean photon number
\begin{equation}\label{energy:2}
    N = |\alpha|^2\cosh{2r}+ 2\sinh^2{r}.
\end{equation}
Then have the following parameter transformations:
\begin{equation}
    r = \sinh^{-1}(\sqrt{\mu N/2}), \quad |\alpha|^2 = \frac{N(1-\mu)}{1+\mu N},
\end{equation}
where $\mu:= 2\sinh^2{r}/N$ is the 'squeezing' parameter that is generated through active mixing, unlike the passive scheme where the squeezing was supplied with the probe. With this new set of variables and transmissivity parameters $\bar{\eta}$ and $\tau$, $\mathscr{H}_\phi$ is rewritten as 
\begin{equation}
\begin{aligned}
\mathscr{H}_{\phi}
={}&4(\bar{\eta}+\tau m)
\left(1+\tfrac{1}{2}\mu N\right)
\\[1mm]
&\times\Biggl[
\frac{N(1-\mu)\left[1+(\bar{\eta}-\tau m)\mu N\right]}
{(1+\mu N)(1+2\mathcal{G})}
\\[1mm]
&\qquad{}+
\frac{(\bar{\eta}-\tau m)\mu N}{2(1+\mathcal{G})}
\Biggr],
\end{aligned}
\label{eq:active_phase_QFI_asymmetry}
\end{equation}
where $\mathcal{G}= \left[
\bar{\eta}(1-\bar{\eta})+\tau^2m^2
\right]\mu N$. 

For the comparison, the energy expressions in Eqs.~\eqref{energy:1} and~\eqref{energy:2} are constrained to the same value of $N$, following Sec.~\ref{subsec:energy}. Both schemes are evaluated at the same mean transmissivity and loss asymmetry, so that they experience identical pairs of arm transmissivities.

\subsection{Results}

We now examine how active mixing modifies the response to
asymmetric loss and compare it with the passive scheme under
the fixed-energy condition. The comparison uses the same
total mean photon number immediately before phase encoding, as discussed before.

Figure~\ref{fig:active_qfi_bounds_tau}(a) shows the active-scheme
phase QFI at $N=4$ for $\bar{\eta}=0.5$, $0.7$, and $0.9$,
with squeezing fractions $\mu=0.1$, $0.5$, and $0.9$.
Unlike the passive results, the active QFI does not generally
increase monotonically with $\tau$. For the smallest squeezing
fraction shown, increasing $\tau$ improves the phase information
throughout the plotted interval. At larger squeezing fractions,
however, interior maxima appear: protecting the phase-encoding
arm initially improves the QFI, but further redistribution
eventually reduces it. Increasing $\tau$ raises $\eta_1$
while simultaneously lowering $\eta_2$. Consequently, improved
transmission through the phase arm comes at the expense of
the reference arm and the information accessible through
intermode correlations. In the active configuration, the
balance between these effects can favor an intermediate
allocation rather than the largest allowed positive asymmetry.

The dependence on the squeezing fraction also differs from
that of the passive scheme. For $\bar{\eta}=0.5$ and $0.7$,
the plotted curves generally yield higher phase information
for smaller $\mu$. For $\bar{\eta}=0.9$, their ordering depends
on $\tau$, and crossings occur. Under the fixed-energy
condition, increasing $\mu$ strengthens the parametric
amplification but simultaneously reduces the coherent input.
The resulting change in the probe therefore does not produce
a uniform improvement in phase information.

Figure~\ref{fig:active_qfi_bounds_tau}(b) expresses these
features through the normalized phase-sensitivity bound,
$\mathcal{R}_{\phi}(\tau)$ in~\eqref{eq:sensitivity_ratio}, at fixed
$\bar{\eta}=0.7$, for
$\mu=0.1$, $0.3$, $0.5$, $0.7$, and $0.9$.
The maxima of the QFI correspond to minima of this bound.
Values below unity identify allocations that improve the
sensitivity relative to symmetric loss, whereas values above
unity indicate a deterioration. For curves with an interior
minimum, increasing the asymmetry beyond the optimal
allocation worsens the sensitivity, even though the phase arm
becomes more transmissive. Thus, unlike the passive case,
maximal protection of the phase arm need not provide the
best precision.

Figure~\ref{fig:active_qfi_bounds_tau}(c) instead fixes
$\mu=0.5$ and compares
$\bar{\eta}=0.5$, $0.6$, $0.7$, $0.8$, and $0.9$.
This panel illustrates how the sensitivity to redistribution
depends on the overall transmission level. The interpretation
must also account for the normalization of $\tau$: the same
change in $\tau$ corresponds to different changes in the
individual transmissivities for different $\bar{\eta}$.
In particular, for $\bar{\eta}=0.5$, the limit
$\tau\rightarrow-1$ removes transmission through the
phase-encoding arm, causing the phase QFI to vanish and the
sensitivity bound to diverge beyond the displayed vertical
range. All normalized curves pass through unity at
$\tau=0$, but this common value does not imply equal absolute
precision, since each curve is normalized by its own
symmetric-loss bound.

Reader should also be informed that we also tested whether asymmetric loss allocation could
compensate for a decrease in the mean transmissivity in the
active scheme, using the same reference--candidate comparison
as in the passive analysis. Within the parameter ranges
examined, this search did not reveal a substantial enhancement.
We therefore omit a separate active-scheme enhancement map
and retain the detailed discussion of this effect for the
passive configuration.

To compare the absolute phase information of the two schemes,
we consider the ratio
\begin{equation}
\mathcal{R}_{H}(\tau)
:=
\frac{
\mathscr{H}_{\phi}^{(\mathrm{P})}(\tau)
}{
\mathscr{H}_{\phi}^{(\mathrm{A})}(\tau)
}.
\end{equation}
Here, $\mathcal{R}_{H}>1$ indicates a passive-scheme advantage,
whereas $\mathcal{R}_{H}<1$ favors the active scheme.

\begin{figure}[tbp]
  \centering
  \includegraphics[width=\columnwidth]{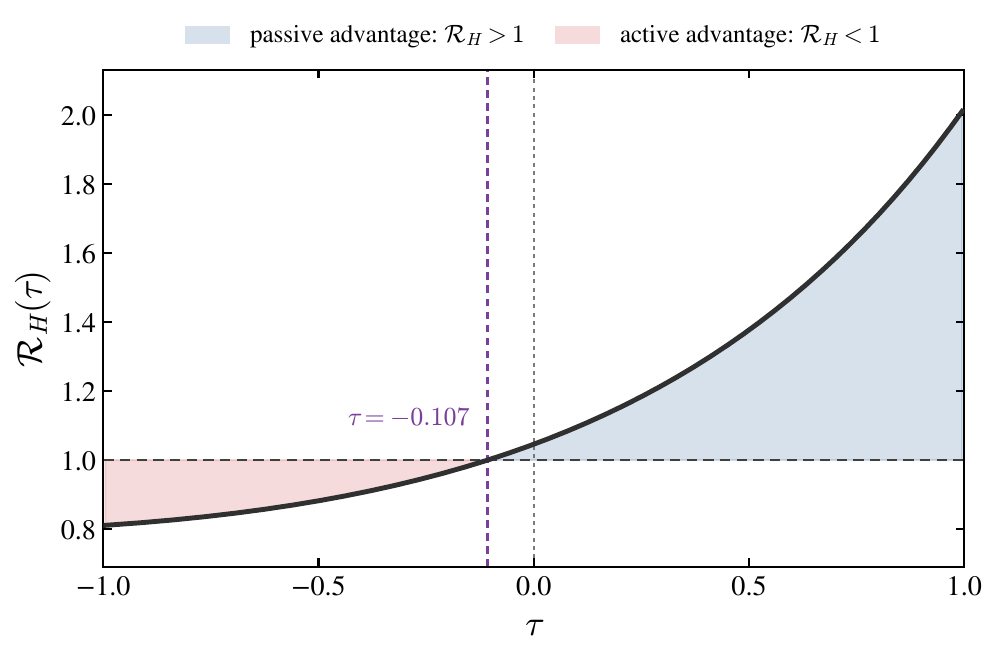}
  \caption{\textbf{Passive-to-active phase-QFI ratio versus relative loss asymmetry.}
The ratio $\mathcal{R}_{H}(\tau)$ is evaluated under the common fixed-energy condition with $N=4$, $\mu=0.5$, $\bar{\eta}=0.7$, and $\omega=\pi/4$. The purple dashed line identifies the crossover at $\tau\simeq-0.107$, where the two schemes have equal phase QFI. The passive scheme is favored for $\tau>-0.107$, while the active scheme is favored for $\tau<-0.107$.}
\label{fig:passive_active_qfi_ratio}
\end{figure}

Figure~\ref{fig:passive_active_qfi_ratio} shows this ratio for
$N=4$, $\mu=0.5$, and $\bar{\eta}=0.7$, with
$\omega=\pi/4$ for the passive probe. For these parameters,
$\mathcal{R}_{H}$ increases monotonically with $\tau$ and
crosses unity at approximately $\tau=-0.107$.
The active scheme is advantageous below this crossover,
where loss is more strongly concentrated in the
phase-encoding arm. Above it, the passive scheme provides
the larger QFI. At symmetric loss, the ratio is approximately
$1.046$, corresponding to a modest passive QFI advantage of
$4.6\%$.

These results show that the preferred mixing configuration
depends on the loss allocation as well as the energy
distribution within the probe. For the parameters considered,
the active scheme is more favorable when the phase arm
suffers sufficiently greater loss, whereas the passive
advantage grows as that arm is protected. The crossover
and the active optimum are parameter-dependent, highlighting
the need to assess the mixing scheme and the loss allocation
jointly.

\section{Conclusions}
\label{sec:conclusion}
 We have investigated how the distribution of loss between the two arms of a Gaussian interferometer affects phase estimation, and how this dependence differs between passive and active mixing schemes. By separating the mean transmissivity from a normalized loss-asymmetry parameter, and by fixing the total mean photon number immediately before phase encoding we isolated the effect of loss allocation from that of the overall loss level and of the probe energy.
For the passive scheme, i.e., a coherent state and squeezed vacuum combined at a balanced beam splitter, the phase QFI depends explicitly on the individual transmissivities, so that two interferometers with identical mean transmission but different loss allocation exhibit different sensitivities. At fixed energy, the QFI increases monotonically as transmissivity is shifted toward the phase-encoding arm, for all mean transmissivities and squeezing fractions considered. Expressed through the normalized sensitivity ratio, this corresponds to a reduction of the phase uncertainty relative to the symmetric configuration, confirming that protecting the phase arm is the optimal strategy for the passive interferometer.
The active scheme, in which the beam splitter is replaced by a parametric amplifier, displays a qualitatively different behavior. The monotonic enhancement with asymmetry survives only in the coherence-dominated regime while at moderate and large squeezing fractions the QFI develops local maxima and then decreases as the asymmetry approaches unity, so that the optimal allocation is no longer the one that maximally protects the phase arm. The comparison of the two schemes at equal energy shows a crossover at $\tau \approx - 0.107$, i.e.,  the active scheme yields a larger QFI when loss is biased toward the phase-encoding arm, while the passive scheme is favored when the phase arm is protected, with a slight passive advantage at symmetric loss. These findings indicate that loss asymmetry may represent a resource in phase estimation, and that the optimal loss allocation depends on the mixing scheme. 

Our results also suggest few additional research directions, including the use of more general Gaussian probes and of unbalanced mixing, as well as the analysis of multi-parameter estimation in which loss itself is a parameter of interest \cite{MonrasParis2007,Crowley2014,Ragy2016}. Related multiparameter precision bounds for the joint estimation of displacement and squeezing in pure Gaussian states have been indeed studied ~\cite{Bressanini2024}. Finally, tt would  be of interest to identify measurement strategies that saturate the QCRB in the asymmetric-loss setting, and to assess how the crossover between passive and active schemes behaves for non-Gaussian probe states. Work along these lines is in progress and results will be reported elsewhere. 

\section*{Acknowledgements}
This work originated from discussions at the Kobit |10> workshop, held in Istanbul in June 2026. MGAP thanks the organizers for the kind invitation, which was instrumental in making this collaboration possible.

\appendix

\section{Final CM and d in explicit form}
\label{appendix:A}
For the passive scheme, our probe is coherent state in the first mode and squeezed vacuum in the second mode, given in~\eqref{eq:probe1}. Since the final forms of Covariance Matrix and displacement vector are too big and hard to display, we define the following shorthand matrices and notations: 
\begin{equation}
\label{eq:passive_shorthands}
\begin{gathered}
v_{\pm}
=
\cosh(2s)\pm\sinh(2s)\cos\delta,
\qquad
v_{\times}
=
\sinh(2s)\sin\delta,
\\[1mm]
c_{\nu}=\cos\nu,
\qquad
s_{\nu}=\sin\nu,
\qquad
\nu\in\{\phi,\theta\},
\\[2mm]
\mathbf V_{\mathrm{sq}}
=
\begin{pmatrix}
v_- & -v_{\times}\\
-v_{\times} & v_+
\end{pmatrix},
\qquad
\mathbf R_\phi
=
\begin{pmatrix}
c_\phi & s_\phi\\
-s_\phi & c_\phi
\end{pmatrix}.
\end{gathered}
\end{equation}
The final covariance matrix is then
\begin{equation}
\label{eq:CohSqzBS}
\mathbf V_P^{f}
=
\begin{pmatrix}
\mathbf V_{11} & \mathbf V_{12}\\
\mathbf V_{21} & \mathbf V_{22}
\end{pmatrix},
\end{equation}
with
\begin{equation}
\label{eq:CohSqzBS_blocks}
\begin{aligned}
\mathbf V_{11}
={}&
\eta_1\mathbf R_\phi
\left(
c_\theta^2\mathbf I_2
+s_\theta^2\mathbf V_{\mathrm{sq}}
\right)
\mathbf R_\phi^{\mathsf T}
+(1-\eta_1)\mathbf I_2,
\\[1mm]
\mathbf V_{12}
={}&
\sqrt{\eta_1\eta_2}\,
c_\theta s_\theta\,
\mathbf R_\phi
\left(
\mathbf V_{\mathrm{sq}}-\mathbf I_2
\right),
\\[1mm]
\mathbf V_{21}
={}&
\mathbf V_{12}^{\mathsf T},
\\[1mm]
\mathbf V_{22}
={}&
\eta_2
\left(
s_\theta^2\mathbf I_2
+c_\theta^2\mathbf V_{\mathrm{sq}}
\right)
+(1-\eta_2)\mathbf I_2,
\end{aligned}
\end{equation}
and the final displacement vector is
\begin{equation}
\label{eq:CohSqzBS_displacement}
\mathbf d_P^{f}
=
\sqrt{2}
\begin{pmatrix}
\sqrt{\eta_1}\,c_\theta
 (c_\phi\beta+s_\phi\gamma)
\\[1mm]
\sqrt{\eta_1}\,c_\theta
 (c_\phi\gamma-s_\phi\beta)
\\[1mm]
-\sqrt{\eta_2}\,s_\theta\beta
\\[1mm]
-\sqrt{\eta_2}\,s_\theta\gamma
\end{pmatrix}.
\end{equation}
where $\beta$ and $\gamma$ denote the real and imaginary components of the coherence amplitude $\alpha$. In our case, we considered a balanced beam splitter and hence we took $\theta = \pi/4$.
Similarly, for the active scheme, we define
\begin{equation}
\label{eq:active_CM_coefficients}
\begin{gathered}
A_j
=
1+\eta_j\!\left[\cosh(2r)-1\right],
\qquad
j\in\{1,2\},
\\[1mm]
C
=
\sqrt{\eta_1\eta_2}\,\sinh(2r).
\end{gathered}
\end{equation}
Using these, the final covariance matrix is
\begingroup
\setlength{\arraycolsep}{3.5pt}
\begin{equation}
\label{eq:active_output_CM}
\mathbf V_A^{f}
=
\begin{pmatrix}
A_1 & 0
    & C\cos\phi & -C\sin\phi
\\
0 & A_1
  & -C\sin\phi & -C\cos\phi
\\
C\cos\phi & -C\sin\phi
          & A_2 & 0
\\
-C\sin\phi & -C\cos\phi
           & 0 & A_2
\end{pmatrix},
\end{equation}
\endgroup
and the final displacement vector is
\begin{equation}
\label{eq:active_output_displacement}
\mathbf d_A^{f}
=
\sqrt{2}
\begin{pmatrix}
\sqrt{\eta_1}\cosh r\,
 (\beta\cos\phi+\gamma\sin\phi)
\\[1mm]
\sqrt{\eta_1}\cosh r\,
 (\gamma\cos\phi-\beta\sin\phi)
\\[1mm]
\sqrt{\eta_2}\sinh r\,\beta
\\[1mm]
-\sqrt{\eta_2}\sinh r\,\gamma
\end{pmatrix}.
\end{equation}

\makeatletter
\let\savedbibliographydevice\bib@device
\def\bib@device#1#2{%
  \vspace*{50pt}%
  \savedbibliographydevice{#1}{#2}%
}
\makeatother

\bibliography{references}

\end{document}